\documentclass[aps,prapplied,reprint,superscriptaddress,amsmath,amssymb]{revtex4-2}
\usepackage[utf8]{inputenc}
\usepackage[T1]{fontenc}
\usepackage{mathptmx}
\usepackage{graphicx}
\usepackage[hidelinks]{hyperref}
\DeclareRobustCommand{\hbar}{{\mkern4mu\mathchar'26\mkern-9mu h}}

\begin{document}

\title{Eliminating the Nuclear Spin Bath in Si/SiGe Quantum Well Heterostructures}

\author{Patrick Daoust}
\affiliation{Institut Lassonde, \'Ecole Polytechnique de Montr\'eal, C.P.~6079, Succ.~Centre-Ville, Montr\'eal, Qu\'ebec, Canada H3C 3A7}
\affiliation{Department of Engineering Physics, \'Ecole Polytechnique de Montr\'eal, C.P.~6079, Succ.~Centre-Ville, Montr\'eal, Qu\'ebec, Canada H3C 3A7}
\author{Sebastian Koelling}
\affiliation{Institut Lassonde, \'Ecole Polytechnique de Montr\'eal, C.P.~6079, Succ.~Centre-Ville, Montr\'eal, Qu\'ebec, Canada H3C 3A7}
\affiliation{Department of Engineering Physics, \'Ecole Polytechnique de Montr\'eal, C.P.~6079, Succ.~Centre-Ville, Montr\'eal, Qu\'ebec, Canada H3C 3A7}
\author{Nicolas Rotaru}
\affiliation{Institut Lassonde, \'Ecole Polytechnique de Montr\'eal, C.P.~6079, Succ.~Centre-Ville, Montr\'eal, Qu\'ebec, Canada H3C 3A7}
\affiliation{Department of Engineering Physics, \'Ecole Polytechnique de Montr\'eal, C.P.~6079, Succ.~Centre-Ville, Montr\'eal, Qu\'ebec, Canada H3C 3A7}
\author{Anthony Nomezine}
\affiliation{Institut Lassonde, \'Ecole Polytechnique de Montr\'eal, C.P.~6079, Succ.~Centre-Ville, Montr\'eal, Qu\'ebec, Canada H3C 3A7}
\affiliation{Department of Engineering Physics, \'Ecole Polytechnique de Montr\'eal, C.P.~6079, Succ.~Centre-Ville, Montr\'eal, Qu\'ebec, Canada H3C 3A7}
\author{Mst Umma Sumaia Akter Meem}
\affiliation{Institut Lassonde, \'Ecole Polytechnique de Montr\'eal, C.P.~6079, Succ.~Centre-Ville, Montr\'eal, Qu\'ebec, Canada H3C 3A7}
\affiliation{Department of Engineering Physics, \'Ecole Polytechnique de Montr\'eal, C.P.~6079, Succ.~Centre-Ville, Montr\'eal, Qu\'ebec, Canada H3C 3A7}
\author{\'Etienne Vaillancourt}
\affiliation{Institut Lassonde, \'Ecole Polytechnique de Montr\'eal, C.P.~6079, Succ.~Centre-Ville, Montr\'eal, Qu\'ebec, Canada H3C 3A7}
\affiliation{Department of Engineering Physics, \'Ecole Polytechnique de Montr\'eal, C.P.~6079, Succ.~Centre-Ville, Montr\'eal, Qu\'ebec, Canada H3C 3A7}
\author{Yuji Yamamoto}
\affiliation{IHP -- Leibniz Institute for High Performance Microelectronics, Frankfurt (Oder), Germany}
\author{Oussama Moutanabbir}
\email{oussama.moutanabbir@polymtl.ca}
\affiliation{Institut Lassonde, \'Ecole Polytechnique de Montr\'eal, C.P.~6079, Succ.~Centre-Ville, Montr\'eal, Qu\'ebec, Canada H3C 3A7}
\affiliation{Department of Engineering Physics, \'Ecole Polytechnique de Montr\'eal, C.P.~6079, Succ.~Centre-Ville, Montr\'eal, Qu\'ebec, Canada H3C 3A7}

\begin{abstract}
The hyperfine interaction with nuclear spins in the host heterostructure is a major source of decoherence for electron spin qubits in silicon (Si) quantum wells (QWs). Although the use of \textsuperscript{28}Si suppresses this interaction within the QW, the electron wavefunction leaks into the silicon-germanium (SiGe) barriers, where \textsuperscript{29}Si and \textsuperscript{73}Ge nuclear spins persist. Eliminating the nuclear spin bath therefore requires the isotopic purification of both Si and Ge. Herein, this work demonstrates the epitaxial growth of nuclear spin-free \textsuperscript{28}Si/\textsuperscript{28}Si\textsuperscript{70}Ge QW heterostructures. The growth is achieved on ex situ grown SiGe-buffered Si wafers by reduced-pressure chemical vapor deposition using \textsuperscript{28}SiH\textsubscript{4} and \textsuperscript{70}GeH\textsubscript{4} precursors with isotopic purities exceeding 99.99\%. Atom probe tomography reveals that no nuclear spins are detected in either the QW or the SiGe barrier, into which the electron wavefunction extends. In the purified SiGe buffer underneath, the residual nuclear spin concentration does not exceed an upper limit of 0.0031 $\pm$ 0.0008 at.\%, as compared to 5.67 at.\% in natural SiGe. The purified layers are also chemically clean, with no traces of carbon and oxygen impurities. Three-dimensional mapping reveals sharp QW interfaces, with widths of 0.9 nm (top) and 1.3 nm (bottom). These heterostructures are key to advancing electron spin qubits in Si/SiGe. They provide additional flexibility to engineer the valley splitting using thinner QWs, without concerns over the electron wavefunction leaking into the SiGe barrier and experiencing hyperfine interactions.
\end{abstract}

\maketitle

\section{Introduction}

Group IV semiconductors form the backbone of semiconductor technology. Beyond the ability to tailor their band structure through alloying, strain, and quantum confinement, these elements offer an additional degree of freedom: their stable isotopes. Isotope effects in Group IV elements were among the earliest to be investigated experimentally. In 1950, measurements on nearly pure, electromagnetically separated isotopes of tin revealed a dependence of its superconducting properties on isotopic mass, providing early evidence for the role of lattice vibrations in superconductivity~\cite{ref1}. Shortly thereafter, Geballe and Hull showed that isotopic enrichment of germanium (Ge) increases its lattice thermal conductivity nearly threefold at 18K by suppressing phonon scattering from isotopic mass disorder~\cite{ref2}. Later measurements on highly enriched \textsuperscript{70}Ge crystals revealed a thermal conductivity maximum one order of magnitude higher than in natural Ge between 13 and 23K~\cite{ref3}.

Today, the ability to isotopically purify Group IV elements is highly sought after for emerging spin-based quantum processors~\cite{ref4}. The depletion of \textsuperscript{29}Si and \textsuperscript{73}Ge, the only nuclear spin-carrying stable isotopes of Si and Ge, is critical. The hyperfine interaction between a confined carrier spin and the surrounding bath of nuclear spins constitutes a major source of spin dephasing and decoherence. Removing the spin-carrying isotopes suppresses this channel, without altering the chemical composition, electronic structure, or processing compatibility of the host material. The benefit is illustrated by the observation of electron spin coherence extending beyond seconds in dilute donor ensembles in highly enriched \textsuperscript{28}Si~\cite{ref5}. The development of spin qubits in Si has brought this concept into a device architecture amenable to electrical control and integration. In recent years, considerable progress has been made in the implementation of high-fidelity quantum operations in Si, including two-qubit gates operating above error-correction thresholds and encoded quantum logic~\cite{ref6,ref7,ref8}. Moreover, the demonstration of single-electron devices across 300 mm wafers illustrates the potential of capitalizing on the processing capabilities developed by the semiconductor industry~\cite{ref9}. Of particular interest here are epitaxial Si/SiGe heterostructures in which electrons are confined in a tensile-strained Si quantum well (QW). Unlike in bulk Si, the nuclear spin environment of electrons in these low-dimensional systems is determined by the isotopic composition of both Si and Ge.

Naturally occurring Si and Ge contain approximately 4.68\% \textsuperscript{29}Si ($I=1/2$) and 7.73\% \textsuperscript{73}Ge ($I=9/2$), respectively, the remaining stable isotopes being nuclear spin-free. The use of enriched \textsuperscript{28}Si in the QW has been central to the development of Si/SiGe spin qubits~\cite{ref10,ref11,ref12}. Note, however, that in, for instance, a Si\textsubscript{0.7}Ge\textsubscript{0.3} alloy of natural isotopic composition nearly 5.6\% of the lattice sites are occupied by nuclear spin-carrying isotopes. Even if the Si constituent of the alloy is entirely depleted of \textsuperscript{29}Si, \textsuperscript{73}Ge still accounts for approximately 2.3\% of all lattice sites. The finite conduction band offset at the Si/SiGe interfaces implies that the electron wavefunction extends into these barriers. The extent of this penetration depends on the QW thickness, the Ge content and strain state of the barriers, the interfacial composition profiles, and the electric field experienced by the electron. The depletion of \textsuperscript{29}Si in the QW does not, therefore, suffice to eliminate hyperfine coupling to the host crystal. Indeed, theoretical investigations have shown that, as the residual \textsuperscript{29}Si concentration is reduced, \textsuperscript{73}Ge in the surrounding SiGe can become the dominant source of hyperfine-induced electron spin dephasing~\cite{ref13,ref14,ref15}. This contribution is particularly relevant to narrow QWs and confinement architectures designed to enhance valley splitting through increased electron overlap with Ge. Although its relative importance in operating qubits depends on the device architecture, nuclear spin dynamics, and competing decoherence mechanisms, suppression of this nuclear spin bath at the materials level would remove an intrinsic constraint on the design of Si/SiGe heterostructures~\cite{ref16}.

Earlier efforts to grow nuclear spin-depleted Si/SiGe heterostructures by molecular beam epitaxy (MBE) yielded residual \textsuperscript{29}Si concentrations as low as 50 $\pm$ 20 ppm~\cite{ref17}, which may reflect the isotopic purity of the source materials. A key step forward would be the realization of nuclear spin-free Si/SiGe heterostructures using chemical vapor deposition (CVD), a growth technique widely employed in the semiconductor industry. This becomes even more relevant as the deliberate incorporation of Ge within the Si QW and the engineering of Si/SiGe interfaces have emerged as effective strategies to control valley splitting~\cite{ref18,ref19,ref20}. The use of isotopically purified Ge would enable these strategies without introducing additional \textsuperscript{73}Ge nuclear spins into the immediate environment of the confined electron.

The availability of a highly enriched \textsuperscript{70}Ge hydride precursor, whose suitability for CVD has been established in recent studies~\cite{ref21,ref22}, opens the possibility of realizing truly nuclear spin-free Si/SiGe heterostructures. In an early work, \textsuperscript{73}Ge-depleted precursors were employed in the development of a silicon quantum processor~\cite{ref23}, but the exact isotopic purity of the resulting heterostructures was not disclosed. Herein, we demonstrate the epitaxial growth of tensile-strained \textsuperscript{28}Si QWs confined by isotopically purified \textsuperscript{28}Si\textsuperscript{70}Ge barriers and, to the best of our knowledge, provide the first quantitative experimental assessment of simultaneous nuclear spin depletion throughout such electron-confining heterostructures. These materials open new opportunities for investigating electron spin coherence and engineering valley splitting in a virtually nuclear spin-free semiconductor environment.

\begin{figure*}
\includegraphics[width=\textwidth]{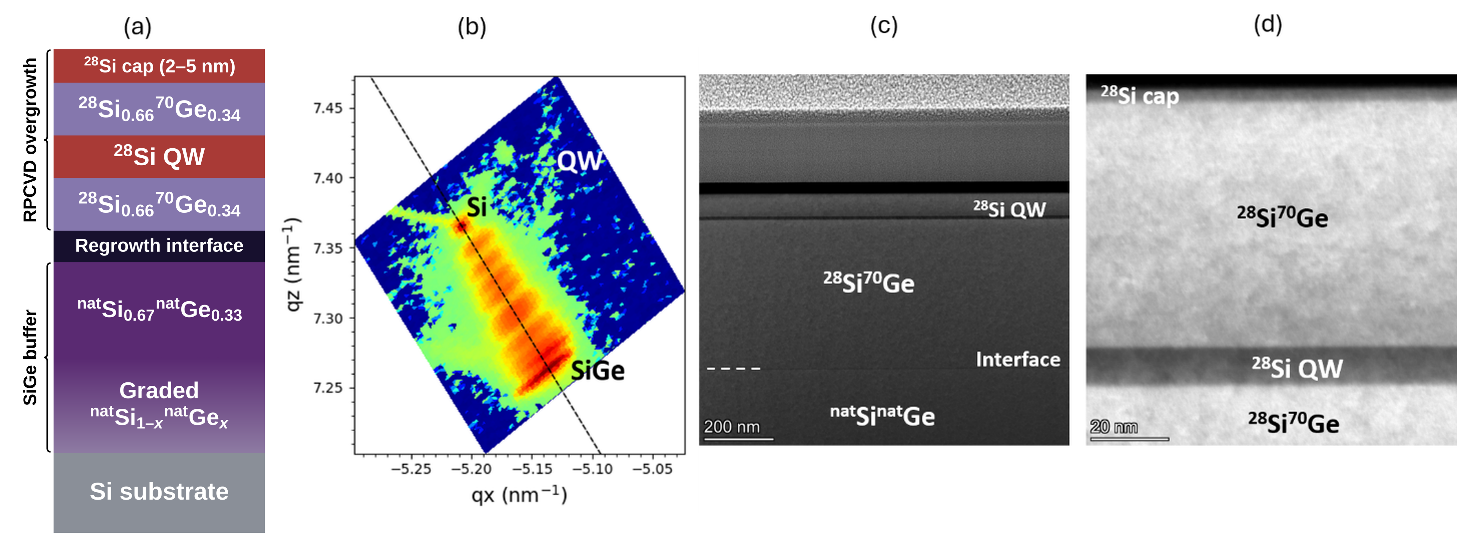}
\caption{\textbf{Growth and structure of the isotopically purified \textsuperscript{28}Si/\textsuperscript{28}Si\textsuperscript{70}Ge QW heterostructures.} (a) Schematic illustration of the layer stack. The \textsuperscript{nat}Si\textsuperscript{nat}Ge buffer was grown using precursors of natural isotopic abundance (nat), whereas the layers above the regrowth interface were grown using \textsuperscript{28}SiH\textsubscript{4} and \textsuperscript{70}GeH\textsubscript{4}. Compositions are nominal and layer thicknesses are not to scale. (b) HR-XRD RSM around the asymmetric $(\bar{2}\,\bar{2}\,4)$ reflection showing the signals of the Si substrate, the SiGe layers, and the QW. The dashed line indicates fully relaxed SiGe. (c) Cross-sectional HAADF-STEM image of the heterostructure. The dashed marker indicates the regrowth interface between the \textsuperscript{nat}Si\textsuperscript{nat}Ge buffer and the 430 nm-thick isotopically purified \textsuperscript{28}Si\textsuperscript{70}Ge buffer. (d) Higher-magnification HAADF-STEM image showing the 10.5 nm-thick \textsuperscript{28}Si QW, the 63.5 nm-thick \textsuperscript{28}Si\textsuperscript{70}Ge barrier, and the 3.4 nm-thick \textsuperscript{28}Si cap.}
\label{fig:1}
\end{figure*}

\section{Experimental Details}

Isotopically purified \textsuperscript{28}Si/\textsuperscript{28}Si\textsuperscript{70}Ge QW heterostructures were grown by reduced-pressure chemical vapor deposition (RPCVD), with QW thicknesses between 3 and 11 nm and SiGe barrier thicknesses between 30 and 80 nm. To minimize isotopic cross-contamination associated with the growth of thick SiGe virtual substrates in the epitaxial reactor, the heterostructures were grown on \textit{ex situ}-grown SiGe-buffered Si wafers, a strategy similar to that employed in a recent work on nuclear spin-free \textsuperscript{70}Ge/\textsuperscript{28}Si\textsuperscript{70}Ge QW heterostructures~\cite{ref22}. These wafers were prepared on 200 mm Si(100) substrates in an industry-standard RPCVD reactor of a BiCMOS pilot line using precursors of natural isotopic abundance (nat). The stack consists of a 4 \textmu{}m-thick step-graded \textsuperscript{nat}Si\textsubscript{1$-$x}\textsuperscript{nat}Ge\textsubscript{x} virtual substrate terminating at \textit{x} = 0.33, followed by a 2.7 \textmu{}m-thick constant-composition \textsuperscript{nat}Si\textsubscript{0.67}\textsuperscript{nat}Ge\textsubscript{0.33} buffer layer. Chemical mechanical polishing (CMP) was then used to reduce the surface roughness associated with the relaxation of the buffer, before the regrowth of a 100 nm-thick \textsuperscript{nat}Si\textsubscript{0.67}\textsuperscript{nat}Ge\textsubscript{0.33} layer. Further details can be found elsewhere~\cite{ref24}.

The growth sequence of the isotopically purified layers is illustrated in Fig.~\ref{fig:1}(a). The surface of the \textsuperscript{nat}Si\textsuperscript{nat}Ge buffer was first prepared by HF and HCl cleaning followed by annealing at 950 $^\circ$C. From this regrowth interface onward, only silane (\textsuperscript{28}SiH\textsubscript{4}) and germane (\textsuperscript{70}GeH\textsubscript{4}) precursors with isotopic purities exceeding 99.99\% were used~\cite{ref21,ref22}. Both precursors were supplied for the growth of the \textsuperscript{28}Si\textsuperscript{70}Ge buffer and barrier, and \textsuperscript{28}SiH\textsubscript{4} alone for the \textsuperscript{28}Si QW and the thin \textsuperscript{28}Si cap. The growth was carried out isothermally at 700 $^\circ$C at a rate of 0.88 nm/s. Although higher temperatures would increase the growth rate, this temperature was selected to limit Si-Ge interdiffusion and preserve the interface abruptness.

The surface morphology and roughness were investigated by atomic force microscopy (AFM), and the dislocation density was evaluated by Secco etching. High-resolution X-ray diffraction (HR-XRD), including reciprocal space mapping (RSM) around the asymmetric $(\bar{2}\,\bar{2}\,4)$ reflection, was performed to evaluate the composition and strain state of the epitaxial layers. The crystalline quality and the structure of the interfaces were examined by transmission electron microscopy (TEM), high-angle annular dark-field (HAADF) scanning transmission electron microscopy (STEM), and energy-dispersive X-ray spectroscopy (EDX) in a Thermo Fisher Scientific Talos F200X G2 operated at 200 kV, using the ChemiSTEM platform and a Super-X windowless four-quadrant silicon drift detector. The isotopic composition of the individual layers, the atomic-scale profiles across the interfaces, and the residual concentrations of nuclear spin-carrying isotopes were determined by laser-assisted atom probe tomography (APT) in a CAMECA Invizo 6000. The APT specimens were cooled down to 25 K, and ion evaporation was induced by a picosecond laser with a wavelength of 257.5 nm and an energy of 35--65 pJ per pulse. Isotope concentrations were corrected for the overlap between the tails of neighboring mass peaks using a Monte Carlo procedure similar to that described previously~\cite{ref21}. Specimens for both TEM and APT were prepared in a Thermo Fisher Scientific Helios 5 UX dual-beam scanning electron microscope using a gallium focused ion beam at acceleration voltages of 5--30 kV, with an amorphous Ge (a-Ge) capping layer protecting the surface of the APT specimens.
\section{Results}

The surface roughness was evaluated by AFM before and after the growth of the isotopically purified layers. For a scan area of 15 $\times$ 15 \textmu{}m$^{2}$, the arithmetic average ($R_{\mathrm{a}}$) and root-mean-square ($R_{\mathrm{q}}$) roughness are 0.3 nm and 0.4 nm for the SiGe buffer, and 0.5 nm and 0.6 nm for the \textsuperscript{28}Si/\textsuperscript{28}Si\textsuperscript{70}Ge heterostructures. Secco etching was conducted before and after the growth to evaluate the dislocation density, which is in the low 10$^{5}$ cm$^{-2}$ range for the SiGe buffer and remains unchanged after the growth of the \textsuperscript{28}Si/\textsuperscript{28}Si\textsuperscript{70}Ge heterostructures. This reflects the high crystalline quality of the grown heterostructures. Figures~\ref{fig:1}(b)--\ref{fig:1}(d) summarize the structural properties of these heterostructures. The success of the epitaxial growth was first established by HR-XRD. Figure~\ref{fig:1}(b) shows the RSM around the asymmetric $(\bar{2}\,\bar{2}\,4)$ reflection. The peaks of the Si substrate and of the SiGe layers both lie on the relaxation line (dashed line), demonstrating that the SiGe buffer is fully relaxed with respect to the Si substrate. Between these two peaks, a series of discrete maxima along the same line reflects the successive steps of the graded virtual substrate. This relaxed SiGe layer, with a Ge content of 33\%, provides the template needed for the growth of the QW, as it imposes an in-plane tensile strain of about 1.3\% on a coherently grown Si layer. Indeed, the diffraction signal of the QW appears at the same $q_{x}$ as the SiGe peak but at higher $q_{z}$, as expected for tensile-strained Si that is lattice-matched in-plane to SiGe. The intensity of this signal is limited due to the low atomic scattering factor, in addition to the small thickness of the QW.

The layer sequence is directly visible in the HAADF-STEM image in Fig.~\ref{fig:1}(c), which displays the regrowth interface, the isotopically purified \textsuperscript{28}Si\textsuperscript{70}Ge buffer, and the QW. This heterostructure is one among many grown with QW thicknesses of 3--11 nm and barrier thicknesses of 30--80 nm. The purified buffer is typically a few hundred nanometers thick, and about 430 nm in this example. It thus separates the QW from the regrowth interface and from the natural isotopes underneath. The higher-magnification image in Fig.~\ref{fig:1}(d) provides more precise details on the QW region. The \textsuperscript{28}Si cap, typically 2--5 nm thick, is 3.4 nm thick in this instance. The \textsuperscript{28}Si\textsuperscript{70}Ge barrier and the \textsuperscript{28}Si QW have thicknesses of 63.5 nm and 10.5 nm, respectively. The layers are continuous and uniform over the imaged area, in line with the sub-nanometer surface roughness and the low dislocation density obtained from AFM and Secco etching.

\begin{figure*}
\includegraphics[width=\textwidth]{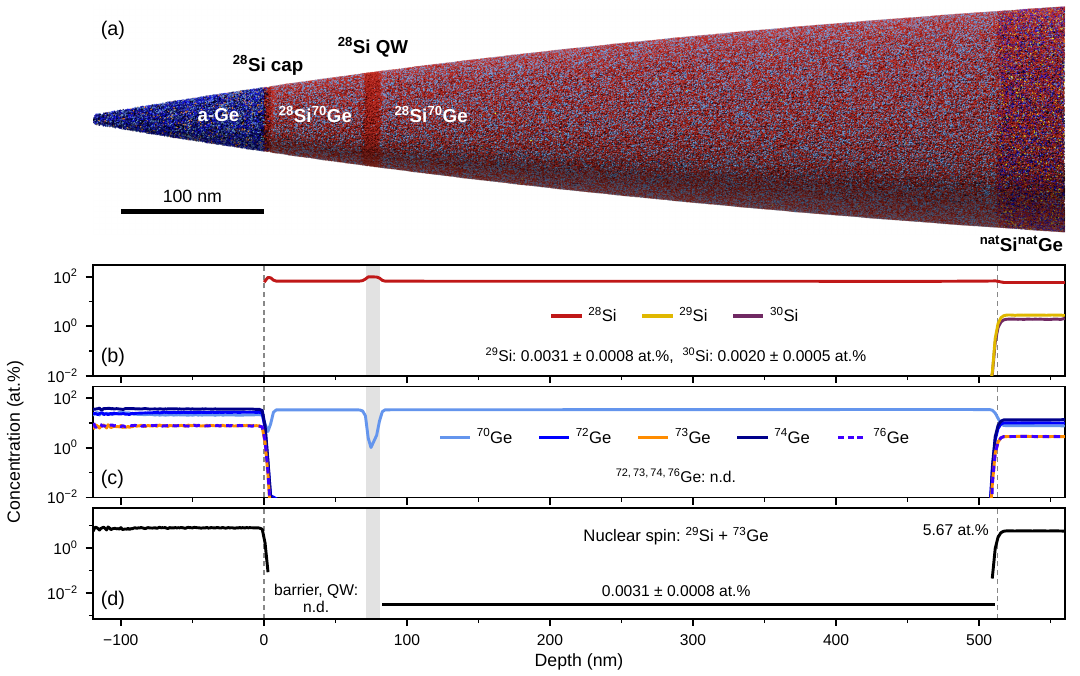}
\caption{\textbf{Isotopic composition across the heterostructure measured by APT.} (a) Three-dimensional atom-by-atom map showing, from left to right, the a-Ge protective layer, the \textsuperscript{28}Si cap, the \textsuperscript{28}Si\textsuperscript{70}Ge barrier, the \textsuperscript{28}Si QW, the isotopically purified \textsuperscript{28}Si\textsuperscript{70}Ge buffer, and the \textsuperscript{nat}Si\textsuperscript{nat}Ge buffer. (b, c) Depth profiles of (b) Si and (c) Ge isotopes, with the same color code as in (a). The values given in the panels are the average concentrations in the purified buffer. (d) Total concentration of the nuclear spin-carrying isotopes \textsuperscript{29}Si and \textsuperscript{73}Ge. The horizontal line indicates the average concentration in the purified buffer; n.d., not detected, i.e., zero within the experimental uncertainty (2$\sigma$). The averages and n.d. assignments were obtained from additional APT measurements of the same heterostructure. The shaded area marks the QW, and the dashed lines indicate the top of the \textsuperscript{28}Si cap, taken as zero depth, and the regrowth interface. The profiles are background-corrected, except in the a-Ge layer, and aligned to the depth scale of the map. The \textsuperscript{29}Si concentrations are upper limits, as \textsuperscript{28}SiH\textsuperscript{++} cannot be distinguished from \textsuperscript{29}Si\textsuperscript{++}.}
\label{fig:2}
\end{figure*}

Having established the structural quality, we now turn to the isotopic and chemical purity. Figure~\ref{fig:2} provides an atom-by-atom, three-dimensional mapping of the isotopic composition of the same heterostructure as that shown in Figs.~\ref{fig:1}(c) and \ref{fig:1}(d). The reconstructed map in Fig.~\ref{fig:2}(a) reveals clearly distinct isotopic compositions in the different layers. The layer thicknesses extracted from APT, 10.4 nm for the QW, about 65 nm for the barrier, and 431 nm for the purified buffer, agree with the STEM values.

The corresponding depth profiles of the Si and Ge isotopes are shown in Figs.~\ref{fig:2}(b) and \ref{fig:2}(c). All stable isotopes of both elements are present in the \textsuperscript{nat}Si\textsuperscript{nat}Ge buffer. Across the regrowth interface, the growth switches from natural to isotopically purified precursors, and all isotopes other than \textsuperscript{28}Si and \textsuperscript{70}Ge are strongly suppressed. The average concentration of each isotope in the individual layers was determined from two additional APT measurements of the same heterostructure. In the purified buffer, which was reached in one of these two measurements, the residual concentrations of \textsuperscript{29}Si and \textsuperscript{30}Si are only 0.0031 $\pm$ 0.0008 at.\% and 0.0020 $\pm$ 0.0005 at.\%, respectively, approaching the sensitivity of APT. The concentrations of \textsuperscript{72}Ge, \textsuperscript{73}Ge, \textsuperscript{74}Ge, and \textsuperscript{76}Ge are zero within the experimental uncertainty. These results are consistent with the isotopic purity of the precursors. The natural isotopes reappear at the opposite end of the profile, where they originate from the a-Ge layer deposited for the APT analysis. The purified heterostructure is therefore enclosed between two natural references measured within the same specimen, which confirms that the suppression of the other isotopes is intrinsic to the grown layers. The profiles also show the expected dip in \textsuperscript{70}Ge at the QW, with a slight gradient that is discussed below.

The heterostructure is also chemically clean. Carbon and oxygen are not detected in the QW and the barrier (data not shown). The only feature is a weak accumulation of oxygen at the regrowth interface, where oxygen reaches a maximum of less than 0.02 at.\% and carbon about 0.002 at.\% within a few nanometers. This interface is located 430 nm below the QW.

\begin{figure*}
\includegraphics[width=0.8\textwidth]{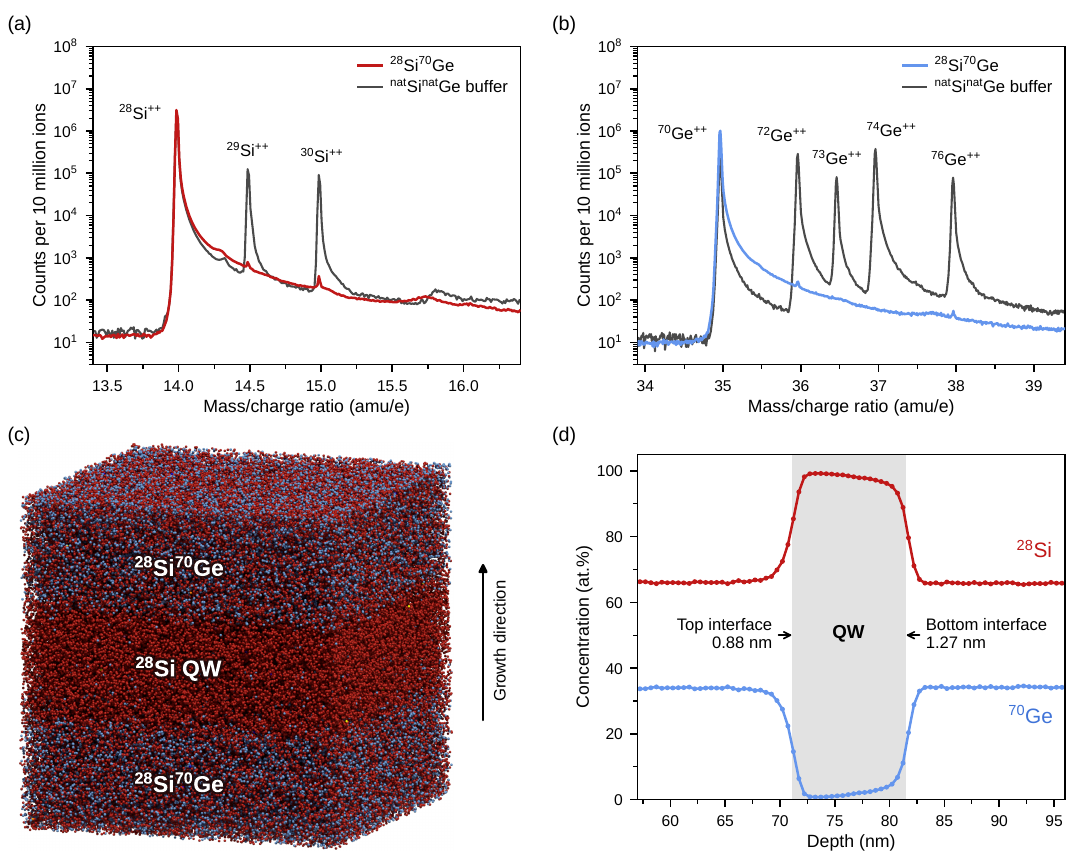}
\caption{\textbf{Isotopic purity and composition of the \textsuperscript{28}Si QW region.} (a, b) APT mass spectra of doubly charged (a) Si and (b) Ge ions from the isotopically purified \textsuperscript{28}Si\textsuperscript{70}Ge layers and the \textsuperscript{nat}Si\textsuperscript{nat}Ge buffer, each scaled to 10 million ions. The spectrum of the purified layers is dominated by the \textsuperscript{28}Si\textsuperscript{70}Ge buffer. The small residual peak at the \textsuperscript{29}Si\textsuperscript{++} position may include a contribution from \textsuperscript{28}SiH\textsuperscript{++}. (c) Three-dimensional atom map of the \textsuperscript{28}Si QW (red: \textsuperscript{28}Si; light blue: \textsuperscript{70}Ge) and the adjacent \textsuperscript{28}Si\textsuperscript{70}Ge layers. (d) Concentration profiles of \textsuperscript{28}Si and \textsuperscript{70}Ge across the QW, in 0.5 nm steps. The shaded area marks the QW, and the depth is measured from the top of the \textsuperscript{28}Si cap. The interface widths (4$\tau$) were obtained from local sigmoid fits to the three-dimensional data and averaged over two APT measurements.}
\label{fig:3}
\end{figure*}

The nuclear spin background, defined as the total concentration of \textsuperscript{29}Si and \textsuperscript{73}Ge, is displayed in Fig.~\ref{fig:2}(d). It drops from 5.67 at.\% in the \textsuperscript{nat}Si\textsuperscript{nat}Ge buffer to 0.0031 $\pm$ 0.0008 at.\% in the purified buffer, a reduction by more than three orders of magnitude. For a random distribution, this corresponds to an increase in the average distance between neighboring nuclear spins from 0.4 nm to 4.8 $\pm$ 0.4 nm. In the QW and the barrier, no nuclear spin-carrying isotopes are detected. The measured concentrations are comparable to or smaller than their uncertainties, and several of them are slightly negative, as expected when a background-corrected signal fluctuates around zero. In the barrier, the two measurements give 0.001 $\pm$ 0.012 at.\% and $-$0.002 $\pm$ 0.019 at.\% for \textsuperscript{29}Si, and $-$0.003 $\pm$ 0.002 at.\% and $-$0.003 $\pm$ 0.004 at.\% for \textsuperscript{73}Ge. In the QW, they give $-$0.007 $\pm$ 0.032 at.\% and $-$0.026 $\pm$ 0.034 at.\% for \textsuperscript{29}Si, and 0.000 $\pm$ 0.001 at.\% and 0.001 $\pm$ 0.001 at.\% for \textsuperscript{73}Ge. The concentrations of both isotopes are therefore zero within the experimental uncertainty. This uncertainty is larger for \textsuperscript{29}Si because the \textsuperscript{29}Si\textsuperscript{++} peak lies on the tail of the intense \textsuperscript{28}Si\textsuperscript{++} peak, and because only a limited number of ions is collected from these thin layers. In the much thicker purified buffer, where the counting statistics are better, the \textsuperscript{73}Ge concentration is also zero, with an uncertainty of only 0.0001 at.\%. The absence of detectable nuclear spins in both the QW and the barrier is the key result of this work. The electron is confined in the QW, but its wavefunction leaks into the adjacent barrier, so that the purification of the QW alone would not suffice to suppress the hyperfine interaction. To the best of our knowledge, this is the first Si/SiGe heterostructure in which chemical purity and the simultaneous isotopic purification of both Si and Ge are quantified at this level.

The isotopic purity can be directly verified in the mass spectra. Figures~\ref{fig:3}(a) and \ref{fig:3}(b) compare the spectra of the isotopically purified layers with those of the \textsuperscript{nat}Si\textsuperscript{nat}Ge buffer grown \textit{ex situ}. The latter exhibits the peaks of all stable isotopes, namely \textsuperscript{28}Si\textsuperscript{++}, \textsuperscript{29}Si\textsuperscript{++}, and \textsuperscript{30}Si\textsuperscript{++} in Fig.~\ref{fig:3}(a), and \textsuperscript{70}Ge\textsuperscript{++}, \textsuperscript{72}Ge\textsuperscript{++}, \textsuperscript{73}Ge\textsuperscript{++}, \textsuperscript{74}Ge\textsuperscript{++}, and \textsuperscript{76}Ge\textsuperscript{++} in Fig.~\ref{fig:3}(b). In contrast, the spectra of the purified layers are dominated by \textsuperscript{28}Si\textsuperscript{++} and \textsuperscript{70}Ge\textsuperscript{++}, while the other isotopes are suppressed by roughly three orders of magnitude, leaving only faint features on the tails of the main peaks. In particular, no peak is visible at the position of \textsuperscript{73}Ge\textsuperscript{++}, consistent with a \textsuperscript{73}Ge concentration of zero within the experimental uncertainty. A tiny peak remains at the position of \textsuperscript{29}Si\textsuperscript{++}. It can be attributed to the purified buffer, which provides most of the ions in this spectrum, given that no \textsuperscript{29}Si is detected in the QW. A non-negligible contribution from hydrogen, through the formation of \textsuperscript{28}SiH\textsuperscript{++} during the APT measurement, cannot be excluded either. The \textsuperscript{29}Si concentrations given above are therefore upper limits.
\begin{figure*}
\includegraphics[width=\textwidth]{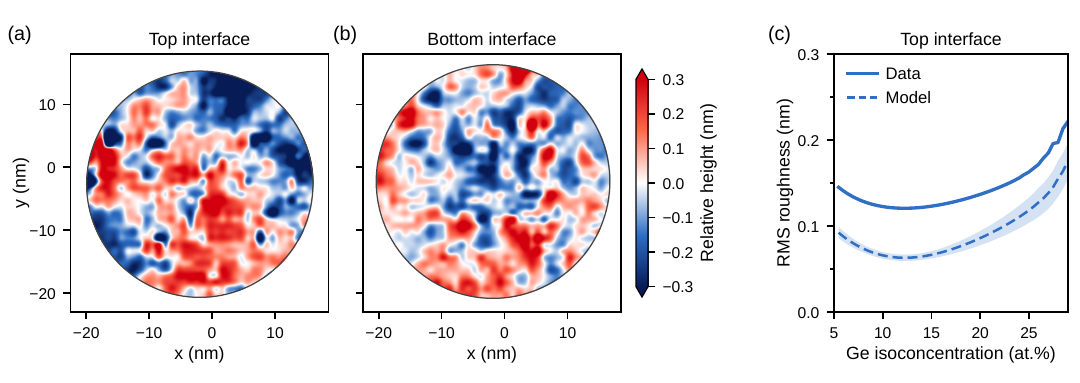}
\caption{\textbf{Morphology of the QW interfaces.} Maps of the (a) top and (b) bottom interfaces of the \textsuperscript{28}Si QW obtained from APT. The color scale shows the local interface height relative to its mean; values beyond $\pm$0.3 nm are shown in the end colors. Interface positions were obtained from sigmoid fits to the concentration profiles of columns spaced 1 nm apart~\cite{ref25}, and interpolated for display. Four outlying fits in (a) were replaced by the mean of their neighbors. (c) Root-mean-square (RMS) roughness of the Ge isoconcentration surfaces at the top interface (solid line) compared with 10 simulated interfaces of the same width (dashed line). The shaded band indicates the uncertainty of the model.}
\label{fig:4}
\end{figure*}
Figure~\ref{fig:3}(c) shows the three-dimensional atom map of the QW region, in which the \textsuperscript{28}Si QW is clearly distinguished from the adjacent \textsuperscript{28}Si\textsuperscript{70}Ge layers. The sharpness of the transitions is quantified in Fig.~\ref{fig:3}(d). The width of the interfaces, defined as 4$\tau$ of a sigmoid function fitted locally to the three-dimensional data~\cite{ref25,ref26}, is 0.88 nm at the top interface and 1.27 nm at the bottom interface. These values are averages of two APT measurements, which agree within 0.01 nm and 0.06 nm, respectively. The top interface is comparable to the sharpest Si/SiGe interfaces reported using the same analysis, with widths of about 0.8 nm~\cite{ref26}.

The Ge content within the QW is not uniform, varying from about 3 at.\% near the bottom interface to about 1 at.\% near the top interface. The gradual decrease in Ge content along the growth direction is consistent with a reservoir effect associated with the preceding growth of the SiGe buffer. This effect is also consistent with the larger width of the bottom interface. Interestingly, the deliberate incorporation of Ge within Si QWs has recently emerged as an effective strategy to engineer valley splitting~\cite{ref18,ref19,ref20}. The present results demonstrate that appreciable concentrations of Ge can be incorporated within the QW while preserving its nuclear spin purity, with no detectable \textsuperscript{73}Ge. This capability effectively decouples Ge incorporation from the associated introduction of nuclear spins, providing additional flexibility in the simultaneous engineering of valley splitting and electron spin coherence.

The morphology of the interfaces is known to influence the behavior of quantum dots and spin qubits, as the arrangement of Si and Ge atoms at the interface affects the valley splitting and its variability from one device to another~\cite{ref26}. An electron in a quantum dot probes the interface over a finite area, so that a one-dimensional profile is not sufficient to describe its environment. Cross-sectional STEM is also limited in this regard, since it provides a projection through the thickness of the lamella and hence averages the interface along the viewing direction. The two interfaces of the QW were therefore mapped in three dimensions using APT. The maps were obtained following the methodology developed in our earlier work on buried Si/SiGe interfaces~\cite{ref25}. Accurate mapping is demanding, because the commonly used reconstruction algorithm assumes a hemispherical specimen apex. This assumption does not hold when the evaporation front crosses an interface between two different materials, and it can introduce an artificial curvature. The reconstruction parameters are therefore optimized for each interface separately. The atomic positions are then converted into a local concentration using a Voronoi tessellation, and the interface is divided into columns of 3 $\times$ 3 nm$^{2}$ spaced 1 nm apart. The concentration profile of each column is fitted with a sigmoid function, whose inflection point and width define the local position and the local width of the interface. More than 1000 profiles were fitted for each interface shown here.

Figures~\ref{fig:4}(a) and \ref{fig:4}(b) display the resulting maps for the top and bottom interfaces. The fluctuations in height are limited, with more than 90\% of the analyzed area, about 37 nm in diameter, lying within $\pm$0.3 nm of the mean position. The RMS values are 0.19 nm for the top interface and 0.14 nm for the bottom interface, comparable to the spacing between adjacent (001) atomic planes (0.14 nm). Two additional measurements yield similar values of 0.16--0.17 nm and 0.11--0.12 nm, respectively. These values are close to the 0.15--0.17 nm obtained for Si/SiGe QWs in our earlier work~\cite{ref25}. Moreover, the larger deviations at the top interface are located predominantly near the edge of the map, where reconstruction artifacts are known to be more pronounced~\cite{ref25}. When only the central half of the area is considered, the RMS value of the top interface decreases to 0.15 nm, identical to that of the bottom interface within the same area. The measured fluctuations should thus be regarded as an upper limit of the actual ones.

The lateral extent of these fluctuations is equally informative. Their autocorrelation decreases to about 0.2 or less at a distance of 3 nm, which corresponds to the size of the columns used in the analysis. No extended terraces or islands are therefore resolved, and the fluctuations are largely uncorrelated from one column to the next, as expected for a random distribution of Si and Ge atoms at the interface. Only a weak correlation, of about 0.1--0.2, persists up to a distance of 6 nm at the top interface. Random alloy fluctuations were identified as the origin of the spread in valley splitting in Si/SiGe quantum dots~\cite{ref26}. This information, combined with the interface widths and the Ge content within the QW, provides realistic input for atomistic calculations of the valley splitting in nuclear spin-free heterostructures.

To separate these random fluctuations from other contributions, Fig.~\ref{fig:4}(c) compares the RMS roughness of the Ge isoconcentration surfaces at the top interface with that of 10 simulated interfaces having the same width and a random distribution of Si and Ge atoms~\cite{ref26}. The measured and simulated curves have the same shape, with a minimum at about 12 at.\% Ge, but the measured roughness is systematically higher, with a minimum of 0.12 nm as compared to 0.06 nm. This difference is expected, since the simulations account only for the interface width and the random arrangement of the atoms, and therefore provide a lower bound for the roughness. When this bound is subtracted in quadrature, the additional roughness amounts to about 0.11 nm. It is nearly independent of the Ge concentration between 5 and 26 at.\%, suggesting a collective displacement of the isoconcentration surfaces. This behavior points to height variations extending over distances larger than the interface width, in line with the weak residual correlation noted above, rather than to additional disorder in the distribution of Si and Ge atoms. Even if attributed entirely to the interface, the additional roughness remains smaller than the spacing between adjacent (001) atomic planes (0.14 nm). The simulated and measured values thus provide estimates of the lower and upper bounds of the intrinsic interface roughness, respectively. Taken together, these results demonstrate that Si/SiGe QW heterostructures with sharp interfaces can be grown with both high chemical purity and high isotopic purity throughout the active region.

\section{Discussion}

The present work demonstrates the feasibility of simultaneously suppressing the nuclear spin-carrying isotopes \textsuperscript{29}Si and \textsuperscript{73}Ge in both the Si QW and the surrounding SiGe barriers. Neither isotope is detected in the QW or in the barrier. To elucidate the implications of this isotopic purity, we examine the contributions of \textsuperscript{29}Si and \textsuperscript{73}Ge to the hyperfine interaction. Let us consider the hyperfine Hamiltonian
\begin{equation}
H_{\mathrm{HF}} = \sum_{j} \mathbf{S}\cdot\mathbf{A}_{j}\cdot\mathbf{I}_{j}
\label{eq:1}
\end{equation}
where $\mathbf{S}$ and $\mathbf{I}_{j}$ are dimensionless electron and nuclear spin operators, respectively, and $\mathbf{A}_{j}$ is the hyperfine tensor in energy units at lattice site $j$. For an unpolarized bath of independent nuclear spins and an electron Zeeman splitting sufficiently large to justify the electron-secular approximation, the variance of the first-order longitudinal Overhauser energy reads
\begin{equation}
\sigma_{\mathrm{HF}}^{2} = \frac{1}{3}\sum_{j} I_{j}\left(I_{j}+1\right)\left|\mathbf{A}_{j}^{T}\hat{\mathbf{b}}\right|^{2}
\label{eq:2}
\end{equation}
where $\hat{\mathbf{b}}$ denotes the electron spin quantization axis. In the contact-interaction approximation, the configurationally averaged variance can be written in terms of a normalized electron envelope $\psi$ as
\begin{equation}
\begin{split}
\sigma_{\mathrm{HF}}^{2} ={}& \frac{1}{3}\sum_{\alpha=29,73} I_{\alpha}\left(I_{\alpha}+1\right)\\ &\times\int n_{\alpha}(\mathbf{r})\,\overline{a_{\alpha}^{2}}(\mathbf{r})\left|\psi(\mathbf{r})\right|^{4}\,d^{3}\mathbf{r}
\end{split}
\label{eq:3}
\end{equation}
Here, $n_{\alpha}$ is the local number density of the nuclear spin-carrying isotope and the mean-square effective contact parameter has units of energy squared times volume squared. Eq.~(\ref{eq:3}) is an envelope-level approximation. A quantitative atomistic treatment must also account for valley interference and the distribution of microscopic hyperfine tensors~\cite{ref13}. For Gaussian quasi-static fluctuations sampled over the nuclear ensemble, the Ramsey envelope decays as $\exp[-\sigma_{\mathrm{HF}}^{2}t^{2}/(2\hbar^{2})]$, yielding
\begin{equation}
T_{2,\mathrm{HF}}^{*} = \frac{\sqrt{2}\,\hbar}{\sigma_{\mathrm{HF}}}
\label{eq:4}
\end{equation}

It follows from Eq.~(\ref{eq:3}) that the relevant quantity is the integral of the squared probability density of finding the electron in the SiGe barrier weighted by the local nuclear spin density and mean-square hyperfine coupling. Increasing the well thickness or the barrier height can only mitigate this contribution. Interestingly, first-principles calculations by Cvitkovich et al. suggest that \textsuperscript{73}Ge can become the dominant source of hyperfine-induced dephasing at residual \textsuperscript{29}Si concentrations below about 1000 ppm for the structures considered in their work~\cite{ref13}. Earlier cluster-correlation calculations had likewise concluded that Si/SiGe QDs employing enriched Si would require enriched Ge as well to benefit from long coherence times~\cite{ref14}. More recently, density functional theory calculations have shown that the narrow QWs favored for large valley splitting place a larger fraction of the wavefunction in the barriers, thereby increasing the hyperfine coupling to \textsuperscript{73}Ge. \textsuperscript{73}Ge and \textsuperscript{29}Si concentrations of about 50 ppm were estimated to suffice for average valley splittings above 500 \textmu{}eV and dephasing times exceeding 15 \textmu{}s in 3-4 nm QWs~\cite{ref15}.

The isotope concentrations measured in this work allow a direct comparison with other heterostructures. In Si\textsubscript{0.66}Ge\textsubscript{0.34} barriers of natural isotopic composition, about 5.7\% of the lattice sites are occupied by nuclear spins. Purifying only the Si atoms in the barriers still leaves 2.6\% of the sites occupied by \textsuperscript{73}Ge, which carries a larger nuclear spin. In contrast, when both Si and Ge are purified, the nuclear spin concentration is zero within the experimental uncertainty in the QW and the SiGe barrier. Further depletion of \textsuperscript{29}Si therefore yields diminishing returns unless Ge is also purified.

The purification of Ge is equally important for the Ge atoms located inside the QW, where the electron density is the highest. If natural Ge were used, the Ge content of 1--3 at.\% measured in the QW would introduce about 0.1--0.2 at.\% of \textsuperscript{73}Ge. This would largely cancel the benefit of using highly enriched \textsuperscript{28}Si. With isotopically purified \textsuperscript{70}Ge, no \textsuperscript{73}Ge is detected in the QW. The incorporation of Ge into the QW, whether unintentional or deliberate, therefore does not compromise its nuclear spin purity.

In a solid-source MBE-grown Si/SiGe heterostructure with a 12 nm QW prepared from a \textsuperscript{28}Si source containing 60 ppm \textsuperscript{29}Si, Struck et al. reported a Hahn-echo decay time of 128 \textmu{}s and a Ramsey dephasing time initially around 20 \textmu{}s~\cite{ref16}. Despite the presence of natural Ge in the barriers, charge noise in conjunction with the nanomagnet was found to dominate the measured frequency fluctuations. The authors attributed the comparatively small observed contribution of \textsuperscript{73}Ge to slow nuclear dynamics on the experimental timescale. Conversely, experiments on exchange-only qubits have identified nuclear magnetic gradients as a major contribution to gate errors~\cite{ref8}. These observations are not contradictory: the equilibrium variance of the Overhauser field, its temporal spectrum, and the noise sampled by a particular control protocol are distinct quantities. Suppressing the nuclear spin population would provide a means of disentangling these magnetic processes from other decohering mechanisms.

The magnitude of the potential improvement can be illustrated without assigning a particular QD geometry. If the \textsuperscript{73}Ge fraction is reduced uniformly from $f_{73}$ to $f_{73}^{\prime}$ while the electronic structure and other hyperfine contributions remain unchanged, Eq.~(\ref{eq:3}) gives
\begin{equation}
\frac{T_{2,\mathrm{HF}}^{*\prime}}{T_{2,\mathrm{HF}}^{*}} = \left[1-\eta_{73}+\eta_{73}\frac{f_{73}^{\prime}}{f_{73}}\right]^{-1/2}
\label{eq:5}
\end{equation}
where $\eta_{73}$ is the initial fraction of the hyperfine variance arising from \textsuperscript{73}Ge. In the Ge-dominated limit ($\eta_{73}=1$), reducing the \textsuperscript{73}Ge abundance from 7.73\% to 100 ppm yields a factor of 27.8 in the ensemble dephasing time. If \textsuperscript{73}Ge initially accounts for 90\% of the variance, however, the same purification yields only a factor of 3.14. These values are illustrative and not predictive. Here, the measured \textsuperscript{73}Ge concentration is zero within the experimental uncertainty. In this limit, Eq.~(\ref{eq:5}) reduces to $(1-\eta_{73})^{-1/2}$, meaning that the ensemble dephasing time is no longer limited by \textsuperscript{73}Ge but by the remaining contributions.

In conventional Si/SiGe heterostructures, increasing the overlap of the electron wavefunction with Ge through a reduction in QW thickness, deliberate interfacial broadening, or incorporation of Ge within the QW can enhance valley splitting while simultaneously increasing exposure to \textsuperscript{73}Ge nuclear spins. The use of nuclear spin-depleted Si and Ge removes this direct coupling to the extent that isotopic purification is achieved. It thus expands the accessible design space for Si/SiGe heterostructures, allowing chemical composition, interfacial characteristics, strain state, and confinement potential to be engineered without the magnetic penalty associated with naturally occurring Ge. This additional degree of freedom is particularly valuable for the simultaneous optimization of valley splitting, spin coherence, and electrical controllability.

\vspace*{0.8cm}
\section{Conclusion}

In summary, this work demonstrates the epitaxial growth of nuclear spin-free \textsuperscript{28}Si/\textsuperscript{28}Si\textsuperscript{70}Ge QW heterostructures on \textit{ex situ}-grown SiGe-buffered Si wafers, using isotopically purified \textsuperscript{28}SiH\textsubscript{4} and \textsuperscript{70}GeH\textsubscript{4} precursors. The QW thickness was varied between 3 and 11 nm, and that of the SiGe barrier between 30 and 80 nm. The heterostructures exhibit a high crystalline quality, with a sub-nanometer surface roughness and a dislocation density in the low 10$^{5}$ cm$^{-2}$ range. APT shows that the concentrations of \textsuperscript{29}Si and \textsuperscript{73}Ge are zero within the experimental uncertainty in both the QW and the SiGe barrier, with no traces of carbon and oxygen impurities. Three-dimensional mapping reveals sharp interfaces, with widths of 0.88 nm and 1.27 nm for the top and bottom interfaces, respectively. The absence of detectable nuclear spins in the barrier is essential, especially when the electron wavefunction extends beyond the QW. These heterostructures therefore provide additional flexibility to engineer the valley splitting, through thinner QWs, interface design, or the incorporation of nuclear spin-free Ge, without the associated hyperfine interactions, thus establishing a promising platform for long-coherence electron spin qubits in Si/SiGe.

\section*{Acknowledgment}

The authors thank J. Bouchard for the technical support with the CVD system. O.M. acknowledges support from NSERC Canada, Canada Research Chairs, Canada Foundation for Innovation, and Defence Canada (Innovation for Defence Excellence and Security, IDEaS), and the Air Force Office of Scientific Research Grant No. FA9550261B011.

\end{document}